# Title: Probing three-dimensional magnetic configurations in a chiral nanostructure with scanning probe microscopy

**Authors and emails**

1. Pamela Morales-Fernández[1,2*], Pamela.MoralesFernandez@cpfs.mpg.de
2. Hayden Jeffrey Binger [1], Hayden.Binger@cpfs.mpg.de
3. Sandra Ruiz-Gómez[1,3], srgomez@ucm.es
4. Jorge Marqués-Marchán[1], Jorge.Marchan@cpfs.mpg.de
5. Iason Konstantinos-Douveas[4], iason-konstantinos.douveas@univie.ac.at
6. Robert Kraft[4], robert.kraft@univie.ac.at
7. Markus König[1], Markus.Koenig@cpfs.mpg.de
8. Nubia Caroca-Canales[1], Nubia.Caroca-Canales@cpfs.mpg.de
9. Dieter Suess[4,5], dieter.suess@univie.ac.at
10. Uri Vool[1], Uri.Vool@cpfs.mpg.de
11. Claas Abert[4], claas.abert@univie.ac.at
12. Amalio Fernández-Pacheco[2], amalio.fernandez-pacheco@tuwien.ac.at
13. Claire Donnelly[1,6,7*], Claire.Donnelly@mat.ethz.ch

**Affiliations**

[1] Max Planck Institute for Chemical Physics of Solids, 01187, Dresden, Germany

[2] Institute of Applied Physics, TU Wien, Wiedner Hauptstr. 8-10,1040 Vienna, Austria

[3] ALBA Synchrotron Light Source, CELLS, Cerdanyola del Valles, 08290, Barcelona, Spain

[4] Faculty of Physics, University of Vienna, 1010 Vienna, Austria

[5] Research Platform MMM Mathematics-Magnetism-Materials, University of Vienna, 1010 Vienna, Austria

[6] Department of Materials, ETH Zurich, 8083 Zurich, Switzerland

[7] PSI Centre for Photon Science, Paul Scherrer Institute, 5232 Villigen PSI, Switzerland.

[*] Correspondence to Pamela.MoralesFernandez@cpfs.mpg.de or Claire.Donnelly@mat.ethz.ch.

**Abstract:**

The patterning of three-dimensional (3D) magnetic nanostructures offers an alternative approach to stabilising topological spin textures and controlling emergent phenomena. In helical nanostructures, the geometric chirality can lead to the emergence of chiral spin textures and non-reciprocal dynamics, phenomena that are commonly associated with intrinsically chiral materials. However, their investigation has mainly been performed with large-scale facility techniques such as synchrotron X-ray and transmission electron microscopy. Here, we harness lab-based scanning probe microscopy to explore the structure and stability of textures within double helix nanostructures. By mapping the stray field with magnetic force microscopy and nitrogen vacancy magnetometry, we observe helical surface charges that allow for the identification of the single domain states. Moreover, such helices can stabilise “locked domain walls”, a magnetostatically bound state in the 3D nanostructure which leads to topological stray fields. We harness the rotational symmetry of the helix to probe the three-dimensional stray field surrounding this bound state, identifying its dipole-like structure. By applying magnetic fields in 3D, we confirm the coupled nature of the domain walls and reveal a highly anisotropic susceptibility in three dimensions. These results not only shed light into a fully 3D magnetic state, but also demonstrate that scanning probe microscopy offers a feasible, lab-based approach for the exploration of free-standing magnetic nanostructures.

**Main manuscript:**

In recent years, the expansion of nanomagnetism into the third dimension has led to an onset of new effects and device opportunities [1,2]. On the one hand, the expansion of the magnetisation vector field to three-dimensional (3D) volumes allows for more complex configurations such as Bloch-point-containing chiral bobbers and torons, and even magnetic hopfions [3–6]. On the other hand, the three-dimensional nanostructuring of materials has led to the stabilisation of Bloch-point-containing domain walls, curvature- and torsion-induced domain wall pinning and diode effects [7–11]. Additionally, it has enabled the realisation of truly three-dimensional artificial spin ice structures exhibiting new collective magnetic phases, emergent charge ordering and geometry- and charge- dependent spin wave dynamics [12–15].

Of particular interest has been the study of helical geometries – where the geometric breaking of inversion symmetry leads to spin spiral single domains [9], non-reciprocal magnon transport [16], and even chirality-selective spin transport effects [17,18]. With the extension to a double helix geometry, inter-helix interactions can lead to intriguing effects. In exchange-coupled helices, these interactions lead to the stabilisation of spin spirals and skyrmions in achiral materials [19–21], while in spatially separated helices, it is possible to induce a bound state consisting of magnetostatically coupled domain walls, which has been shown to lead to topological textures in the magnetic induction, and to exhibit tunable, oscillatory dynamics [22,23].

While the field of three-dimensional nanomagnetism offers a number of opportunities to explore emerging phenomena, accessing these systems experimentally presents significant challenges, requiring advanced nanofabrication and characterisation techniques. Many studies rely on advanced synchrotron X-ray and transmission electron microscopy, such as magnetic tomographic techniques. Indeed, in this way direct imaging of the three-dimensional configuration of 3D nanostructures has revealed the presence of Bloch point singularities occurring at geometric defects [7,19,20]. In double helix nanostructures, pairs of “locked” coupled domain walls have also been observed [22]. These consist of a head-to-head and a tail-to-tail transverse domain walls, whose equilibrium orientation is reversed relative to the direction expected from the curvature of the nanostructure, due to the magnetostatic interaction between independent helical branches.

While such direct imaging is invaluable for the understanding of specific configurations, the reduced availability and time restrictions of such approaches has meant that systematic measurements to explore parameter spaces remain challenging. In contrast, many advances in two-dimensional nanomagnetism, including the study of material properties and domain wall motion, have relied on more accessible, lab-based approaches such as magneto-optical Kerr effect and magnetic force microscopy [24–28]. Extending such techniques to three-dimensional nanostructures could provide complementary approaches for systematic studies, demonstrated by a few emerging studies combining MFM and MOKE with advanced X-ray and electron microscopy in 3D nanostructures, including nanowires and exchange-coupled helices, demonstrating the potential of this approach [29–32].

Here we present scanning probe measurements of a fully free-standing magnetic nano double helix to explore the configuration, and stability, of single and multi-domain states in the system. By applying magnetic force microscopy and scanning nitrogen vacancy magnetometry, we determine the existence of a curvature and torsion-induced contrast associated with the single domain state of a helical magnetic nanostructure. Exploiting the rotational symmetry of the helix, we image the stray field configuration from different orientations with respect to pairs of coupled domain wall pairs nucleated in independent helical branches of the nanostructure, identifying a three-dimensional surrounding stray field reminiscent of a dipole. Finally, we explore the stability of these coupled domain walls by applying fields in different directions in 3D, determining that the susceptibility of the domain walls is highly anisotropic in 3D, defined by different reversal pathways of the locked domain wall state that depend on their 3D orientation. In this way, not only do we gain important insight into the 3D nature of coupled domain walls in double helix nanostructures, but we also identify scanning probe techniques as a robust lab-based approach to systematically study three-dimensional magnetic nanostructures.

## Scanning probe imaging of 3D magnetic nanostructures.

Magnetic cobalt nano double helices were fabricated by focused electron beam-induced deposition (FEBID) using the 3D printing f3ast software [33] and $Co_2(CO)_8$ as the precursor gas (Figure 1a). This precursor has been used to produce high-purity magnetic cobalt nanostructures [34]. To enhance mechanical stability and reduce vibrations during scanning probe measurements, a non-magnetic Pt supporting leg was deposited using FEBID at the end of the nanostructure (Figure 1b), as in [29]. To measure the magnetic configuration of the samples, two complementary scanning probe techniques were employed. First, magnetic force microscopy (MFM) measurements were performed using two different probes: a conventional MFM probe (Figure 1c), and a custom probe consisting of an atomic force microscopy (AFM) cantilever functionalised with a cobalt (Co) nanotip grown by FEBID, with a sharp apex diameter ($25 \pm 13$ nm, Figure 1d). MFM measurements were complemented by nitrogen-vacancy (NV) magnetometry (Figure 1e), to provide a quantitative, non-invasive map of the magnetic stray field, allowing for independent characterization and validation of the magnetic contrast observed by MFM.

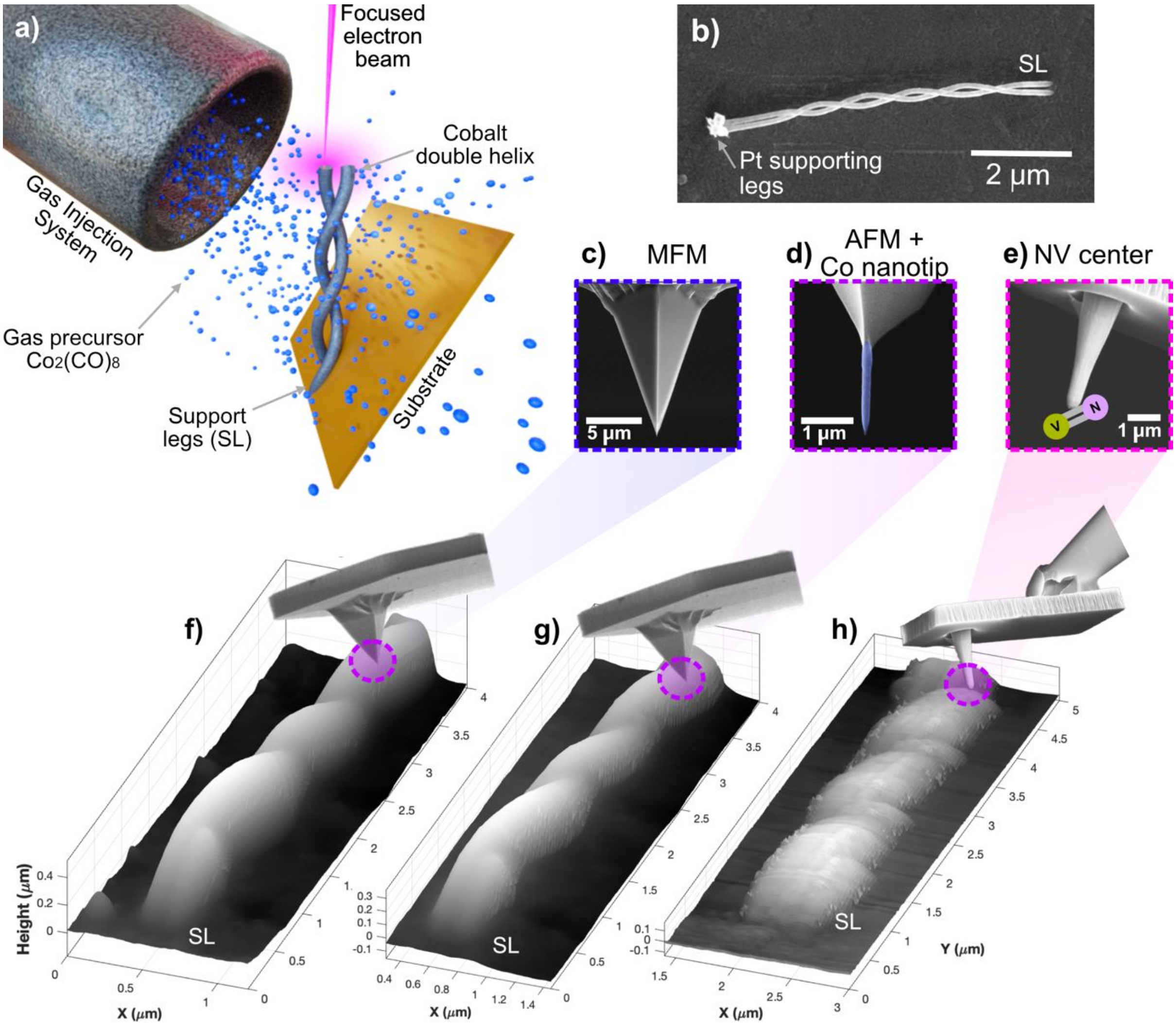

**Figure 1: Direct-write fabrication of free-standing double helices and characterization with scanning probe techniques:** a) Focused electron beam induced deposition (FEBID) was used to grow free-standing cobalt nano double helices, starting from the supporting legs (SL). b) The resulting nanostructures are parallel to the substrate and incorporate a stabilizing non-magnetic Pt leg that provides mechanical stability during scanning probe measurements. Scanning probe was performed using c) magnetic force microscopy (MFM) with a custom atomic force microscopy (AFM) probe functionalized with a Co nanorod at the tip. d) Three-dimensional MFM topography scan demonstrating the spatial resolution achieved with the Co nanorod over three helical turns extending from the support-leg region. e) Nitrogen-vacancy (NV) magnetometry using an NV centre implanted in a diamond integrated into an AFM-like probe. f) Three-dimensional NV magnetometry topography scan demonstrating the reduced spatial resolution. SEM image of the NV probe reproduced with permission from Qnami [35].

One of the main challenges when performing scanning probe microscopy on free-standing FEBID nanostructures is their mechanical stability. This concern applies to both the scanning probe tip and the 3D magnetic nanostructure being investigated. It is therefore needed to assess whether the nanostructures can withstand the mechanical interaction during scanning without undergoing damage or deformation, while also considering potential modification or damage to the tip itself. To address these challenges, the scanning parameters were optimised to minimise mechanical damage while ensuring reliable image acquisition, as described in the Supplementary Information Section 1. Following the optimisation, topographic maps of the sample shown in Figure 1 f, g, and h were successfully acquired for the conventional MFM probe, the custom Co nanotip, and the NV diamond tip, respectively.

In all cases, the double helix nanostructure is clearly resolved from the topography height maps, indicating the robustness of the measurements and confirming that the helix remains stable during the scan. However, compared with the SEM image in Figure 1b, the topography maps exhibit a substantial lateral broadening. The helical nanowires, with a radius of 100 ± 10 nm in the SEM image, exhibit apparent radii of $302 \pm 8$ nm, $235 \pm 13$ nm and $690 \pm 30$ nm when imaged with the conventional MFM probe, Co nanotip and NV tips, respectively. We attribute this reduction in spatial resolution to tip–sample convolution, which is particularly relevant when imaging 3D structures. While spatial resolutions down to 10 nm have been demonstrated in AFM and MFM imaging of relatively planar samples using Co nanotips [36], imaging the present nanostructures is constrained by the three dimensional probe geometry and its limited access to different topographic features. This means that even though the Co nanotip has a sharp apex (~25 nm), its relatively large nanowire diameter (~160 nm) contributes to the lateral broadening of the imaged features. Nevertheless, based on the improved resolution with respect to the conventional MFM probe, the custom Co nanotip was selected for subsequent imaging of the magnetic configuration. The broadening effect is even more pronounced for the NV probe, whose less sharply defined geometry further limits spatial resolution (Supplementary Information Section 2). Nevertheless, both techniques successfully resolve the double-helix features while preserving the structural integrity of the sample, demonstrating their potential for characterising the magnetic properties of 3D nanostructures.

## Single-domain curvature induced contrast in the 3D nano double helix

Having confirmed the mechanical stability of the helices during the scanning probe measurements, we next move to imaging their magnetic configurations. We first consider uniformly magnetised states consisting of a single helical magnetic domain in each helix, hereafter referred to as “parallel” states. In these configurations, the magnetisation follows the local tangent of the nanohelix, forming a helical texture consistent with previous studies of magnetic nanohelices [9,16,19,37,38]. These states that are prepared by applying an *ex situ* saturating magnetic field of ~400 mT parallel to the long axis of the helices using a permanent magnet. Upon removal of the field, the magnetisation relaxes toward the locally preferred direction imposed by the helical geometry, resulting in a remanent helical texture. Reversing the direction of the applied field produces two opposite remanent configurations, referred to as “parallel-up” and “parallel-down” states, shown schematically in Figure 2a.

To image the configuration, MFM was operated in two-pass lift mode with a lift height of 120 nm (see Supplementary Information Section 1). In MFM imaging, the measured contrast can be influenced by non-magnetic interactions, particularly electrostatic forces that may be correlated with sample topography [39,40]. Such contributions may be particularly relevant when imaging free-standing FEBID nanostructures, whose pronounced height variations can give rise to spatially varying tip-sample electrostatic interactions. Furthermore, the sharp apex and high aspect ratio of Co nanotips may increase their sensitivity to near-field interactions [41], potentially contributing to the measured contrast. To isolate the magnetic MFM signal of the single domain parallel states, a “tip-differential” imaging method based on the controlled magnetization of the MFM probe [40,42] was employed. The same sample in the same magnetic state was measured with the tip magnetized in opposite directions using external magnetic fields of opposite sign. The resulting images were then subtracted to eliminate the electrostatic contribution (Supplementary Information Section 3).

After removing the electrostatic contribution, the MFM images of the double helix (Figure 2b) show a clear non-zero alternating magnetic contrast that reverses when switching between the up and down parallel states (Figure 2c, d respectively). This non-zero contrast differs from that of straight, uniformly magnetized cylindrical nanowires, where MFM contrast is typically confined to the wire ends, with no significant magnetic contrast along the body [43–46]. This contrast observed along the double helix therefore suggests that the contrast observed here arises from the three-dimensional geometry of the nanowire.

To independently verify the magnetic contrast observed by MFM, scanning NV magnetometry was performed. Unlike MFM, NV magnetometry provides a quantitative, non-invasive measurement of the sample’s stray magnetic field projected along the NV axis. This is achieved by detecting shifts in the optical detected magnetic resonance frequencies associated with the NV electron spin transitions. A two-pass lift mode with a lift height of 100 nm was used for measurements with the NV. The resulting magnetic field map (Figure 2f) reveals an alternating stray field signal along the nanostructure, consistent with the MFM observations. The measured field ranges between −3 and +3 mT, demonstrating the presence of stray fields despite the magnetic moments being expected to align predominantly along the axis of the nanowire, tangential to the surface due to shape anisotropy.

To compare MFM and NV measurements, line profiles were extracted along the nanostructure (Figure 2g). For the parallel-up state the MFM phase signal reverses from positive to negative along the line profile. When reversing to the parallel-down magnetic state, the contrast along the line profile effectively inverts, confirming that the signal is magnetic. The NV signal measured in the parallel-down state exhibits a similar spatial modulation and periodicity to the MFM profile, providing independent confirmation of the curvature-induced magnetic contrast observed by MFM. Notably, although the two techniques probe different physical quantities and provide distinct magnetic contrast mechanism, both techniques resolve signals corresponding to the same underlying magnetic features with comparable spatial resolution, as indicated by the similar spatial extent of the signal modulations. This demonstrates that scanning NV magnetometry can resolve the magnetic texture of the double helix with a spatial resolution comparable to that achieved by MFM using the Co nanotip.

To understand the origin of the observed curvature induced contrast, we performed finite element micromagnetic simulations to compare the surface charges of a pair of straight nanowires (Figure 2i) to double helices with increasing torsion (Figure 2 j, k). Volumetric magnetic charges were also considered but found to be negligible (Supplementary information Section 4). While both straight nanowires and helical nanowires exhibit strong surface charges at their ends, a significant difference between the geometries is observed when considering the charge density in the middle of the structures. For the straight wires, as one would expect from the parallel magnetisation, the surface charge strength along the nanowire is effectively negligible. In contrast, introducing curvature and torsion to form a double helix (Figure 2j) produces a quasi-tangential equilibrium magnetisation [47], resulting in an increase of the surface charge density along the nanowire bodies by approximately one order of magnitude, which generates a spatially modulating charge along the helical geometry, consistent with the contrast observed in MFM and NV measurements. Increasing the torsion of the helix (Figure 2k) enhances the magnitude and spatial frequency of the surface charges.

We can understand the presence of these surface charges by considering the competition between exchange and magnetostatic energies. Exchange favours a smooth magnetization distribution, whereas magnetostatic energy favours configurations that minimize magnetic surface charges. When a straight nanowire is curved, these competing contributions result in the magnetisation tilting at the inner and outer surfaces, resulting in residual surface charges with opposite sign. When twisting a nanowire into a helix, these surface charges then form a spiralling structure, following the three-dimensional geometry of the double helix, and resulting in a non-zero magnetic contrast observed with MFM and NV.

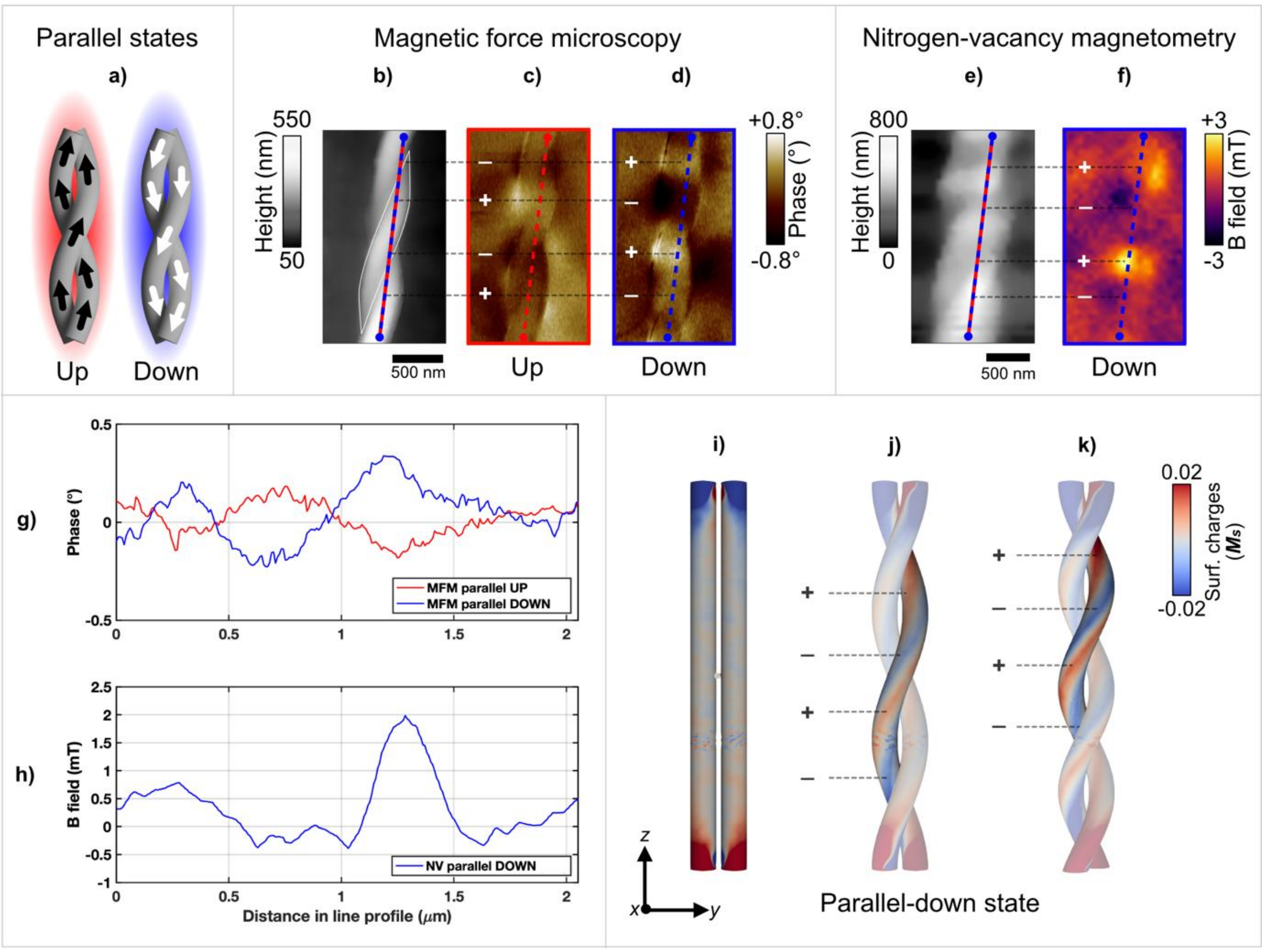

**Figure 2: Curvature-induced magnetic contrast in parallel domain configurations revealed by scanning probe techniques:** a) Schematics of the parallel-up and parallel-down states in the double helix. MFM characterization, with the b) topography over one helical turn and magnetic phase images of the c) parallel-up and d) parallel-down states, respectively, after removing the electrostatic contribution using a tip-differential imaging. Bright ($+$) and dark ($-$) magnetic regions indicate positive and negative phase shifts, respectively. e, f) NV magnetometry characterization of the parallel-down state showing the topography and the magnetic field, respectively. The magnetic field exhibits an alternating $+ - + -$ modulation over one helical turn, consistent with the MFM observed contrast. Line profiles along the scanned region showing g) the reversal of MFM contrast between the parallel-up and -down states and h) the similar spatial modulation observed in the NV measurement of the parallel-down state. Micromagnetic simulations of the surface charge distribution for i) a pair of parallel nanowires, and (j-k) double helices with increasing torsion and curvature, illustrating the emergence and magnitude increase of surface charges due to twisting.

## Identifying locked domain walls by their local 3D stray field with MFM

Having established that the helical geometry leads to a non-zero contrast for parallel helical domain states that can be detected with MFM and NV, we now turn to the investigation of a multi-domain state within the double helix. Indeed, the double helix nanostructures can host domain wall pairs that are coupled by magnetostatic interactions, and that have been shown to exhibit oscillatory dynamics reminiscent of a simpler harmonic oscillator [23]. However, their configuration and stability to stronger external magnetic fields have not yet been explored.

To initialize these configurations, a saturating magnetic field is applied perpendicular to the main axis of the double helix (Figure 3a). Upon removal of the field, the magnetic moments relax into the curvature-preferred direction, resulting in pairs of transverse domain walls aligned with the direction of the initializing field. In this resulting “unlocked” configuration, the surface charges associated with these walls are concentrated on the outer surfaces of the helices (Figure 3b). For helices with larger pitch and smaller helical diameter, the magnetostatic interaction between the two helices becomes stronger, favouring a reversal of the transverse domain wall configuration. This reversal concentrates the surface charges of the transverse walls in the inner regions of the double helix, leading to a strongly coupled, or “locked” domain wall pair configuration (Figure 3c). In this state, the magnetic flux is continuously channelled between the two helices, giving rise to vortices in the magnetization and antivortices in the surrounding free space [22,23].

Here, we use this preparation protocol in combination with geometrical parameters of the double helix that favour the stabilisation of locked domain walls, allowing us to characterise their three-dimensional stray fields and investigate their stability under external static magnetic fields. For this, we first take advantage of the rotational symmetry of the double helix to explore the 3D stray field surrounding the locked domain wall pair. The locked domain walls are initialised with three different orientations of the field within the plane perpendicular to the long axis of the helix. This results in three effectively equivalent states that are rotated about the helix long axis and have different orientations with respect to the MFM probe: parallel to the MFM probe, antiparallel, and perpendicular (Figure 3d).

When we consider the domain walls initialised with field parallel and antiparallel to the MFM probe (Figure 3 f, g respectively), we observe a significantly different contrast compared to the single domain state. A strong, localised MFM signal is measured on the top surface of the helix, that is positive and negative for the initialising field parallel and antiparallel to the MFM probe, respectively. In the point-dipole approximation, the MFM phase shift is related to the vertical magnetic force gradient by

$$\Delta\varphi = -\frac{Q}{k}\frac{\partial^2}{\partial z^2}\left(\boldsymbol{m}_{tip} \cdot \boldsymbol{B}_{sample}\right),$$

where $Q$ and $k$ are the cantilever quality factor and spring constant, respectively [48,49]. As a result, for a given tip magnetisation, a dark contrast is expected when the stray field is parallel to the tip direction, whereas a bright contrast is expected when the two are antiparallel [40,50]. The reversal of the localized contrast is therefore consistent with the initial presence of the locked domain walls and the subsequent reversal of the domain-wall stray field. Its polarity and spatial distribution are compatible with the expected response of locked domain wall pairs, supporting their identification in these measurements.

When considering domain walls oriented perpendicular to the MFM probe (Figure 3h), a bright and dark contrast is observed across the two nanowires. This bipolar contrast originates from the stray field associated with magnetic flux closure in the locked configuration and is reminiscent of a magnetic dipole. The cylindrical geometry of the double helix geometry enables the locked domain wall pairs to be reconfigured along different transverse directions. This reconfigurability allows us to probe their three-dimensional stray field from different orientations as shown schematically in Figure 3d, e) (for more information on contrast interpretation see Supplementary Information Section 5). The markedly different MFM contrast patterns highlight the importance of the relative orientation between the domain walls and the probe and allow us to gain insight into the three-dimensional field configuration surrounding these three-dimensional magnetic nanostructures.

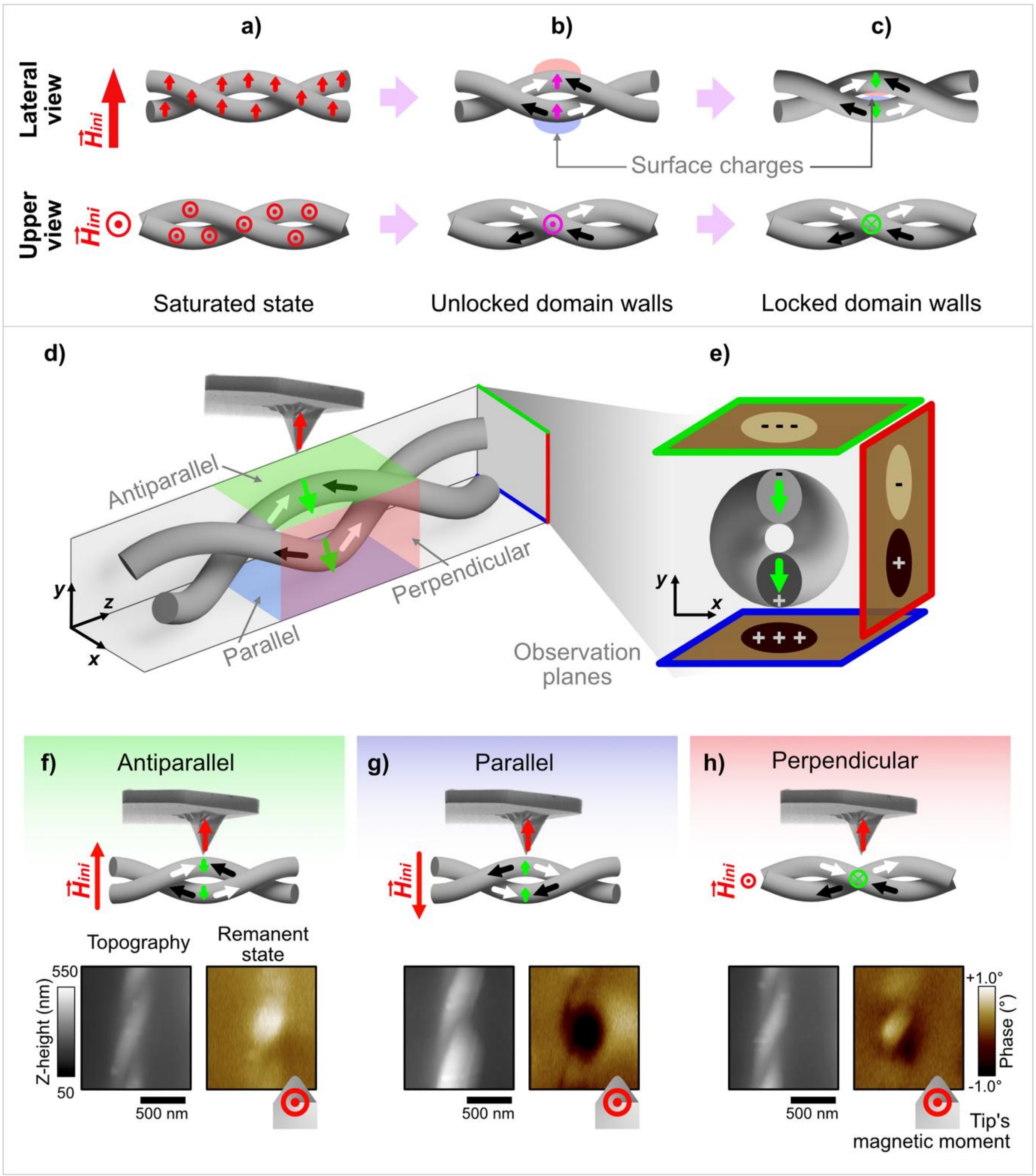

**Figure 3: Coupled domain walls in the double helix revealed by MFM:** Initialization of the coupled domain wall state schematics from lateral and top views (the latter obtained after rotating the helix by 90° about its main axis). a) Under and external saturating magnetic field, the magnetization aligns with the applied field. b) Upon field removal, the magnetization relaxes into the curvature-preferred direction, generating pairs of transverse domain walls aligned with the previous field direction. c) For helices with a small radius and large pitch, the transverse walls undergo a magnetostatically driven reversal due to their strong mutual interaction, resulting in a locked domain configuration. d) Equivalent observation planes used to probe the three-dimensional nature of the stray field generated by the coupled domain walls using MFM. The probe magnetisation direction is used as the reference axis to define three observation planes: antiparallel to the domain-wall axis (green), parallel to the domain-wall axis (blue), and perpendicular to it (red). e) Cross-sectional view of the helix showing the domain-wall orientation and the corresponding observation planes, together with schematics of the expected MFM contrast for the dipole-like stray-field configuration. Depending on the observation plane, distinct arrangements of bright and dark contrast are observed: f) A bright MFM contrast is observed when the tip magnetization is parallel to the magnetization of the locked domain walls. g) A dark contrast is observed when the tip magnetization is antiparallel to that of the locked walls. h) When the coupled domain walls are oriented parallel to the substrate and perpendicular to the tip magnetization, the resulting MFM contrast resembles that of a magnetic dipole.

## Anisotropic stability of locked domain walls to 3D magnetic fields

For any bound state, the question of stability to external stimuli is relevant, especially when considering possible applications. To probe the stability of the locked domain walls, we image the configuration under the application of *in situ* magnetic fields applied along different directions. Prior to the measurements with an *in situ* applied magnetic field, the switching field of the MFM Co nanotip was measured to be 20 mT along its main axis (Supplementary information 6). Since this value exceeds the magnetic fields applied during the measurements, the tip magnetisation direction is expected to remain unchanged, allowing changes in the MFM contrast to be attributed to the evolution of the magnetic state in the sample.

The stability of the locked domain walls was investigated for two regimes. First, by applying a magnetic field in the plane $(\hat{x}, \hat{y})$ perpendicular to the long axis of the helix $(\hat{z})$, the stability of the domain walls under field applied parallel, perpendicular and antiparallel to the domain wall axis $(\hat{y})$ is explored. Second, we apply a field parallel to the long axis of the helix $(\hat{z})$, which acts to “tear apart” the domain walls, testing their coupling strength. In this way, we obtain an overview of the stability of the bound domain wall pair, and how this depends on the relative orientation of the field and their position in the 3D nanostructure.

We first consider the case with the fields applied in the plane of the domain walls, perpendicular to the long axis of the helix (Figure 4). Specifically, the field was applied perpendicular (Figure 4a), parallel (Figure 4b) and antiparallel (Figure 4c) to the magnetisation in the domain wall cores. For each case, a schematic of the relative direction of the magnetic field, tip moment, and domain wall pair is given in the centre of Figure 4. MFM images of the locked domain walls are then given for zero field, and as a function of increasing field for the three cases, allowing one to not only identify the presence of the locked domain wall, but to also identify the field at which the magnetic configuration changes.

For all three directions of applied field relative to the domain wall direction, contrast corresponding to the locked domain wall state is observed both at zero and low magnetic fields, indicating that the state is correctly nucleated, and that the bound state is robust to small perturbations. When the fields are increased in magnitude, a clear angular dependence is observed. For the fields applied perpendicular and parallel to the domain walls (Figure 4 a, b, respectively), the state remains relatively unchanged up to approximately 10 mT. However, when the field is applied antiparallel to the domain wall direction (Figure 4c), the state is observed to switch at a much lower field of $4.5 \pm 1.0$ mT, indicating that the locked domain wall state is particularly susceptible to fields aligned antiparallel to the domain wall core.

This strong directional dependence of the stability of the domain walls can be understood when one considers how the locked domain wall state forms, as revealed with simulations [51]: after saturation, the domain walls first fall into a “curvature-preferred” unlocked domain wall configuration, before the domain walls dynamically reverse direction due to their magnetostatic coupling. Here, when the field is applied antiparallel to the domain wall core, the field essentially acts to overcome the magnetostatic interaction between the domain walls and return the domain walls to the “curvature-preferred” unlocked configuration (Figure 4c). In this case, the contrast following the change can be seen to switch from positive to negative phase signal, confirming this reorientation of the domain walls and the formation of the unlocked state, represented by the green line in Figure 4d, which remains stable due to the external applied field in a window field range ($\sim 4.5 \pm 1.0 - 8.7 \pm 1.2$ mT). In contrast, when the magnetic field is applied parallel to the domain wall core (blue profile in Figure 4d), or perpendicular to it (red profile in Figure 4d), there is no longer a “simple” transformation involving the reorientation of the domain walls. Instead, the state changes abruptly, consistent with the higher decoupling fields observed in these geometries. This behaviour demonstrates an anisotropic stability of the locked domain walls under fields applied along different directions. The experimentally determined threshold fields are represented in Figure 4e with coloured points, with a spline interpolation connecting the measured data points given in grey as a visual guide to illustrate the angular dependence of the switching field. The grey shaded region represents the field orientations and magnitudes relative to the domain wall axis for which the locked configuration remains stable, while fields outside this region lead to a state change.

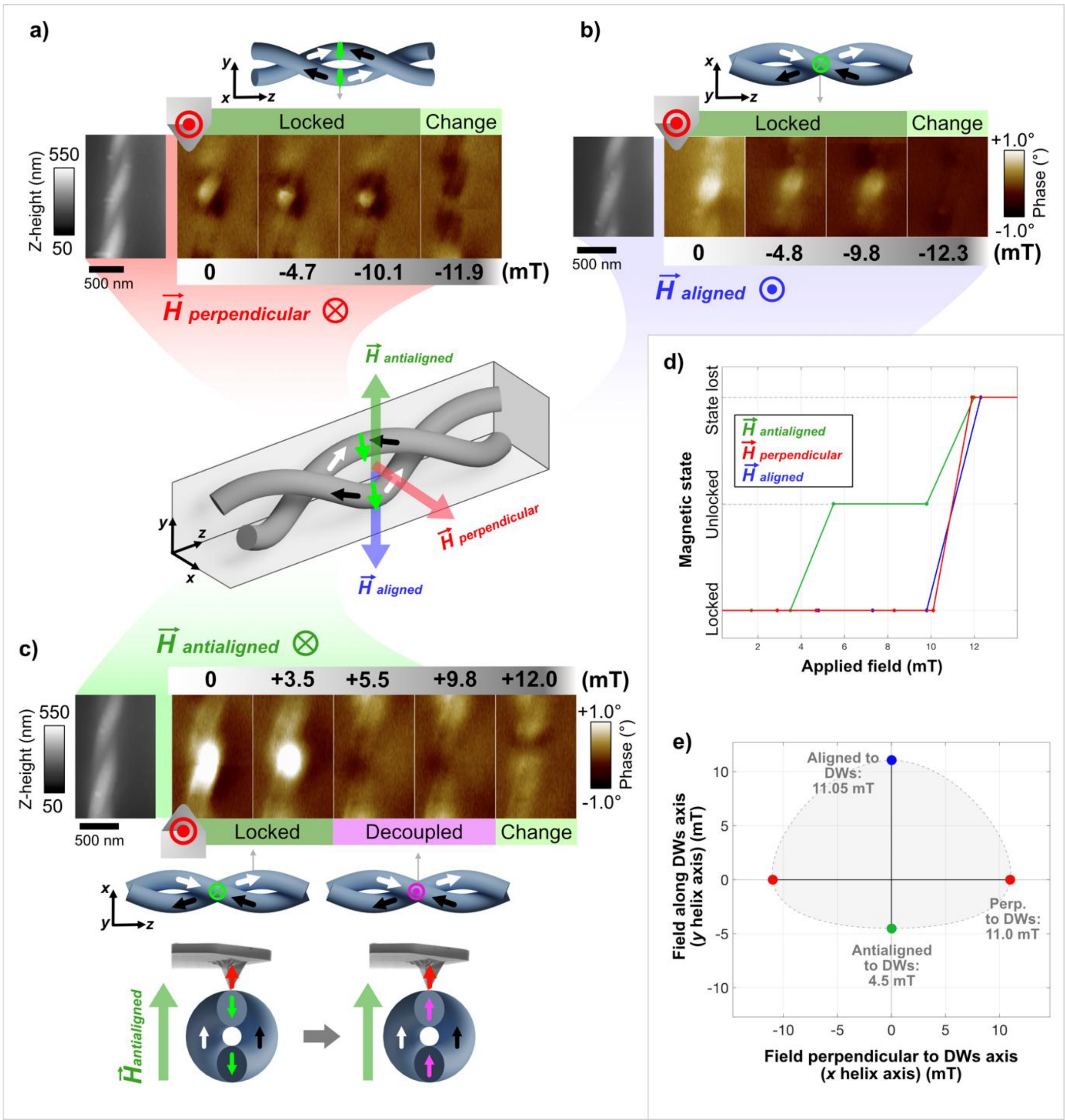

**Figure 4: Anisotropic locked domain wall stability:** Stability of the locked domain wall pair under in-situ applied magnetic fields. a) Magnetic field applied perpendicular to the domain wall axis, with the locked state remaining stable up to -10 mT. b) Magnetic field applied parallel to the axis of the coupled domain walls, with the locked states remaining stable around 10 mT. c) Magnetic field applied perpendicular to the axis of the coupled domain walls, inducing a transition from the locked to the unlocked state around 5 mT, followed by complete annihilation of the domain wall state at +12 mT. d) Magnetic-state transitions from locked to unlocked to state lost as a function of applied magnetic field for fields oriented perpendicular (red), parallel (blue), and antiparallel

(green) to the domain-wall core. e) Experimental critical-field values measured at four field orientations within the plane perpendicular to the helix main axis. The shaded region is an illustrative spline interpolation connecting the measured points and it included for visualization purposes only.

## Decoupling of the bound locked domain wall state with longitudinal fields

Finally, we consider a magnetic field applied parallel to the long axis of the helix (Figure 5a). Since the locked domain wall state consists of a pair-to-pair and tail-to-tail domain walls, the longitudinal field is expected to drive the two walls in opposite directions, and thus “tearing apart” the locked domain wall state. Indeed, when the state is imaged as the magnetic field is increased from zero in Figure 5b, initially the locked domain walls can be observed to be robust to the applied field. An abrupt change in the magnetic configuration is then seen after a field of 9 mT is applied to the sample, indicating that the locked domain wall state has been destroyed (Figure 5c). In this geometry, the field drives domain walls propagation, increasing the size of the domain parallel to the field direction, as shown schematically in Figure 5c [23]. This behaviour provides insight into the stability of the magnetostatically coupled walls and supports their interpretation as a bound state.

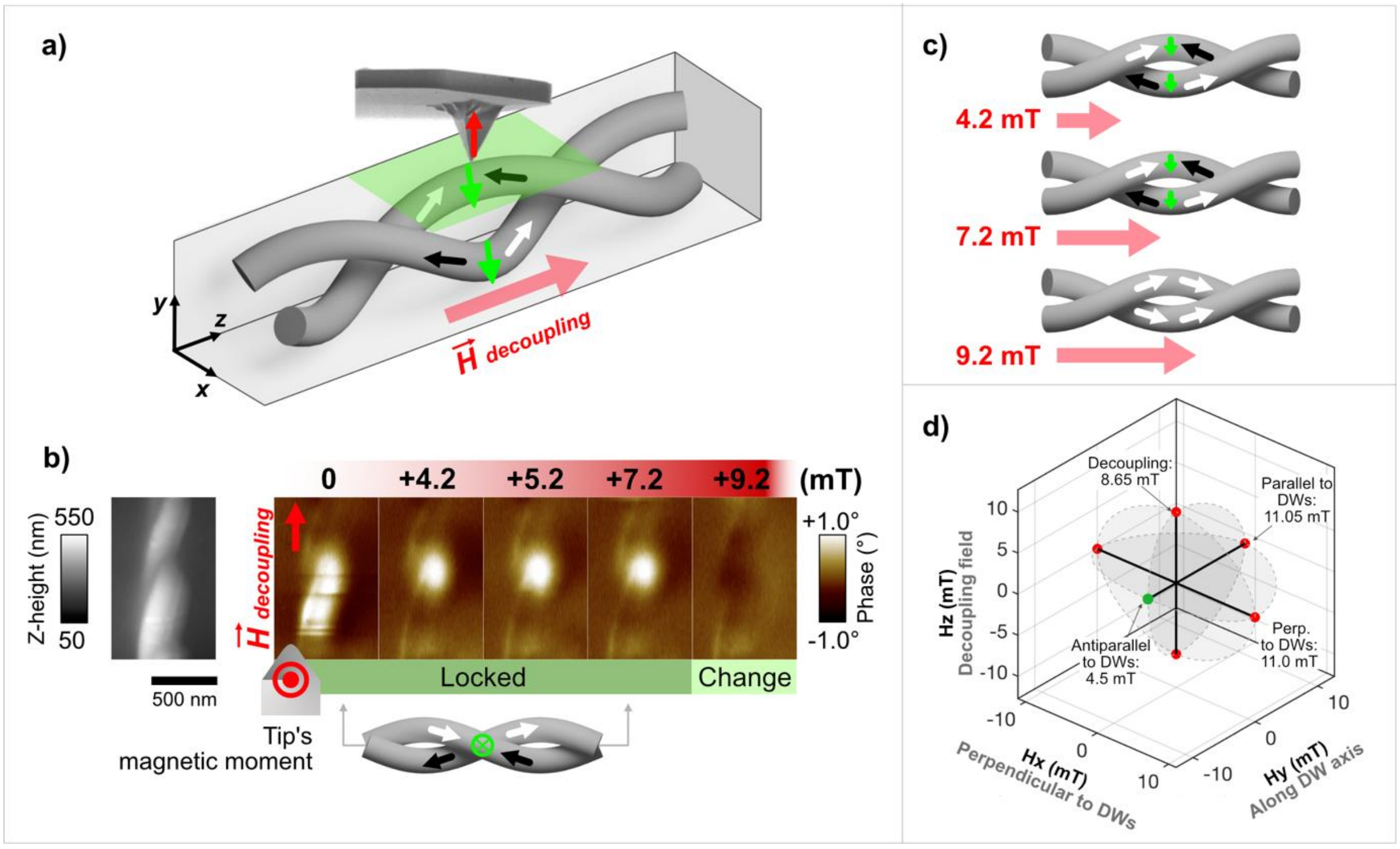

**Figure 5: Tearing apart the locked walls:** a) MFM setup for imaging the coupled domain walls under an in situ magnetic field applied parallel to the main helix axis, allowing the strength of the magnetostatic coupling to be quantified. b) MFM images acquired with increasing magnetic field, showing that the locked domain walls persist up to 7.2 mT. c) Schematic interpretation of the field-induced transition: the locked state remains stable under a field applied parallel to the helix axis until a critical field is reached, beyond which the domain walls are torn apart and the system transitions to a single-domain configuration. d) Three-dimensional critical field as a function of the field orientation relative to the locked domain-wall axis, revealing a pronounced anisotropic response.

This combination of angular-dependent field protocols reveal a pronounced directional dependence of the stability of the locked domain wall state (Figure 5d). The lowest transition field occurs for a field opposing the wall-core magnetization, consistent with a pathway involving core reversal. A longitudinal field instead drives the head-to-head and tail-to-tail transverse walls in opposite directions, competing with their magnetostatic binding. The measured angular dependence therefore reflects how the applied field couples to the internal magnetization and relative positions of the constituent walls. These results show that magnetostatic locking stabilizes the pair against distinct field-driven perturbations, with substantially different thresholds depending on the field direction. Combined with the ability to initialize differently oriented locked states, this offers a means of reconfiguring their directional stability within the same nanostructure.

## Conclusions

In this work, we use scanning probe magnetic microscopy to explore the configuration and stability of bound domain wall pairs in a free standing three-dimensional magnetic nanostructure. Specifically, we identify the presence of a curvature-torsion-induced contrast in helical nanostructures that is nonzero even in the parallel domain states, indicating the presence of non-uniform stray fields induced by the helical geometry, and offering a route to identify magnetic configurations by stray field mapping.

Exploiting the rotational symmetry of the helix, we demonstrate that the locked domain wall state can be nucleated and reconfigured at different orientations within the three-dimensional structure. This approach allows us to investigate the three-dimensional stray-field distribution surrounding the domain walls, which exhibits a dipole-like character. By combining this method with the application of three-dimensional magnetic fields, we reveal a strong dependence of the locked state's stability on the field direction. While the bound state remains robust against relatively high fields along most probed directions, a much lower field is sufficient to reverse the domain wall direction when applied antiparallel to the domain wall cores. This distinct reversal pathway proceeds through multiple steps, enabling reversible switching between locked and unlocked states. These results highlight the crucial role of the relative orientation between the magnetic field and the three-dimensional magnetic configuration in determining its stability and reversal pathways.

Finally, the successful application of both magnetic force microscopy and nitrogen vacancy magnetometry to explore the physics of three-dimensional magnetic nanostructures provides a lab-based alternative to the well-established approaches making use of less accessible techniques such as synchrotron X-rays or transmission electron microscopy. This ability to probe the three-dimensional magnetic configuration in delicate free-standing nanostructures represents an exciting opportunity to perform more systematic and extensive exploration of their behaviour, which is necessary for the development of future devices.

## Methods:

**Sample preparation:** Double helices geometries were designed using the open-source software Blender. The resulting structures were then converted into SEM-readable streamfiles using the open-source f3ast algorithm [33], allowing them to be processed by the microscope’s pattern generator. The structures were subsequently prepared by focused electron beam induced deposition (FEBID) in a FEI Helios Nanolab 660 SEM system using a $Co_2(CO)_8$ gas precursor at 6 kV and 60 pA. The base pressure of the chamber was $6.4 \times 10^{-7}$ mbar, increasing to $1.35 \times 10^{-6}$ mbar during growth. The resulting Cobalt nano double helices had a nanowire diameter of 110 nm, a helical pitch of 1820 nm, and a helical radius of 170 nm. Additionally, Pt supporting legs were deposited by FEBID using a precursor with an 80% Pt concentration, at an acceleration voltage of 6 kV and a beam current of 55 pA, under the same chamber pressure conditions. These supports were introduced to improve the mechanical stability of the free-standing 3D nanostructures and minimise vibrations during scanning probe imaging. The nanostructures were subsequently annealed under an argon atmosphere at 800 mbar to minimize structural deformation while reducing oxygen and carbon impurities in the nanowires. The temperature was ramped from 20°C to 250°C over one hour, held at 250°C for three hours, and then cooled to room temperature over four hours.

**Custom Co nanotip probe fabrication and MFM characterisation:** Custom Co nanotip probes were fabricated by directly growing a Co nanopillar by FEBID on a non-magnetic AFM cantilever (NANOSENSORS PPP-FMR). $Co_2(CO)_8$ was used as the gas precursor at a beam energy of 30 keV and a beam current of 0.34 nA. The base pressure was $5.8 \times 10^{-7}$ mbar, increasing to $2.51 \times 10^{-6}$ mbar during growth at a growth rate of 30 nm/s. The resulting nanotips had a high aspect ratio of approximately 11.3, with a length of $1820 \pm 20$ nm and a diameter of $161 \pm 22$ nm. The nanotips also exhibited a sharp apex, with a diameter of $25 \pm 13$ nm. MFM measurements were performed in tapping mode with a two-pass lift mode using a Bruker Dimension Icon Atomic Force Microscope equipped with an in-situ magnetic field setup for applying in-plane and out-of-plane fields. Measurements were performed with a lift height of 120 nm and at a drive frequency of 66.3 kHz.

**NV magnetometry characterisation:** NV magnetometry imaging was performed using a Qnami ProteusQ scanning NV microscope along with Qnami’s Quantilever MX+. Additionally, a small out of plane bias field of ~1 mT was applied to lift the degeneracy between the $m_s = \pm 1$ states. Topography measurements were acquired in contact mode, while magnetic-field measurements were performed in two-pass mode at a lift height of 100 nm. The lift height reduced the stray-field strength to smaller than that of the applied bias field to ensure no overlap of the ODMR resonances, facilitating magnetic-field extraction from their frequency separation [52,53].

**Micromagnetic simulations:** Micromagnetic simulations were performed using a computational framework incorporating jaxFMM [54]. This adaptive, GPU-parallel implementation of the Fast Multipole Method in JAX enables efficient evaluation of magnetostatic interactions. The parallel nanowires and double helices consisted of a scaled-down version of the real-size system. The nanowire diameter of both was 25 nm while the helices had helix radius = 30 nm and helix pitch = 500 and 600 nm. The exchange length was of approximately 5 nm. The exchange stiffness was set to $A = 1.3 \times 10^{-11}$ J/m and a saturation magnetization of $M_s = 8 \times 10^5$ A/m. The magnetization was relaxed following the application of a magnetic field parallel to the main axis, initializing the parallel-up state.

**Spline interpolation of the critical-field for visualization purposes**. The angular dependence of the critical-field magnitude was reconstructed using a parametric cubic spline interpolation implemented in MATLAB through the “cscvn” function [55]. Four points corresponding to the critical-field values along the principal coordinate axes were used to define the interpolation in each plane. The function constructs a piecewise cubic polynomial curve passing through the supplied points, with continuous first and second derivatives at the connecting points, ensuring a smooth transition between the different angular directions. The resulting spline was evaluated over the desired angular range to obtain a continuous representation of the critical-field anisotropy. This approach provides a smooth interpolation between the four characteristic directions while avoiding the introduction of additional control points or extrapolation beyond the defined angular range.

**Author contributions:**

P.M.-F., C.D. and A.F.-P. conceived the project. The samples were fabricated by P.M.-F. with the support of M.K., C.D., A.F.-P. The samples were annealed by P.M-F. with the support of N.C.-C. and S.R.G. The Co nanotips for the MFM measurements were prepared by J.M.-M. MFM measurements were performed by P.M.-F. with the support of S.R.-G., J.M.-M. and C.D.

NV measurements were performed by H.B. with the support of P.M.-F., C.D and U.V. Micromagnetic simulations were prepared by I.K.-D. and C.A. with the support of P.M.-F., C.D., R.K. and D.S. The data analysis was performed by P.M.-F. with the support of H.B. and C.D. The results have been interpreted by P.M.-F. and H.B. with the support of S.R.-G., J.M.-M., C.A., C.D. and A.F.-P. The manuscript was written by P.M.-F. and C.D. with contributions of all authors.

## Use of large language models:

During the preparation of this manuscript, the authors at times used OpenAI exclusively for language editing, including grammar correction and improvements to sentence structure and readability. The authors reviewed and edited all suggested changes and assume full responsibility for the final content.

## Acknowledgements:

This work was supported by the Max Planck Society through the Lise Meitner Excellence Program, funding from the European Research Council (ERC) under the ERC starting Contract No. 101116043 (3DNANOQUANT) and the European Community under the Horizon 2020 Program, Contract No. 101001290 (3DNANOMAG). S. R.-G. acknowledges funding from Spanish MCIN/AEI through Project PID2024-155385NA-C32. I.K.-D., C.A. and D.S. acknowledge funding from the Austrian Science Fund (FWF) 10.55776/I6068. We thank the group of Dr. Seunghyun Khim from the Max Planck Institute for Chemical Physics of Solids in Dresden, Germany.

## Competing interests

The authors declare no competing financial interests.

## Data availability

The data supporting the findings of this study will be made available open access following publication of this manuscript.

## Code availability

The codes used for data analysis and micromagnetic simulations are available from the corresponding author upon sensible request.

## Supplementary information:

Provided as complementary document.